\documentclass[aps,prl,twocolumn,footinbib,superscriptaddress,showpacs,floatfix,preprintnumbers]{revtex4-2}

\usepackage[utf8]{inputenc}

\usepackage{cancel}
\usepackage{comment}

\usepackage[dvipsnames]{xcolor}      
\definecolor{lcolor}{rgb}{0.5,0,0}
\definecolor{citcolor}{rgb}{0,0.0,1}

\usepackage[breaklinks,colorlinks,urlcolor=blue,citecolor=citcolor,linkcolor=lcolor,linktoc=all]{hyperref}
\usepackage{color}
\usepackage{graphicx}	
\graphicspath{{./figures/}}
\usepackage[utf8]{inputenc}
\usepackage{amsmath}
\usepackage{amssymb}
\usepackage{amsfonts}
\usepackage[ragged]{footmisc}
\usepackage{slashed}
\usepackage[capitalise]{cleveref}
\usepackage{dsfont}
\usepackage{enumerate}

\makeatletter
\g@addto@macro\bfseries{\boldmath}
\makeatother

    \DeclareFontFamily{U}{wncy}{}
    \DeclareFontShape{U}{wncy}{m}{n}{<->wncyr10}{}
    \DeclareSymbolFont{mcy}{U}{wncy}{m}{n}
    \DeclareMathSymbol{\Sh}{\mathord}{mcy}{"58}

\usepackage{tikz}
\usepackage[customcolors]{hf-tikz}
\usepackage{mciteplus}

\usetikzlibrary{arrows,cd,shapes,decorations.pathmorphing,decorations.markings,shadings}
\tikzset{
  big arrow/.style={
    decoration={markings,mark=at position 1 with {\arrow[scale=4,#1]{>}}},
    postaction={decorate},
    shorten >=0.4pt},
  big arrow/.default=blue}

\newcommand{\bbone}{\text{\usefont{U}{bbold}{m}{n}1}}
\MakeRobust{\bbone}

\newcommand{\Lbar}{\overline{\Lambda}}

\renewcommand{\epsilon}{\varepsilon}

\newcommand{\as}{\alpha_s}

\usepackage[acronym]{glossaries}
\newacronym{LO}{LO}{leading-order}

\newacronym{QM}{QM}{quark matter}

\newacronym{QCD}{QCD}{quantum chromodynamics}

\newacronym{HTL}{HTL}{Hard-Thermal-Loop}

\newacronym{UV}{UV}{ultraviolet}

\newacronym{IR}{IR}{infrared}

\newcommand{\MSbar}{$\overline{\text{MS}}$}

\begin{document}

\title{Complete four-loop pressure of cold and dense quark matter}

\preprint{HIP-2026-29/TH}

\author{Tyler Gorda}
\email{gorda.1@osu.edu}
\affiliation{Center for Cosmology and AstroParticle Physics (CCAPP) and Department of Physics, The Ohio State University, Columbus, OH 43210, USA}
\author{Aapeli Kärkkäinen}
\email{aapeli.karkkainen@helsinki.fi}
\affiliation{Department of Physics and Helsinki Institute of Physics, P.O.~Box 64, FI-00014 University of Helsinki, Finland}
\author{Aleksi Kurkela}
\email{aleksi.kurkela@uis.no}
\affiliation{Faculty of Science and Technology, University of Stavanger, 4036 Stavanger, Norway}
\author{Pablo Navarrete}
\email{pablo.navarrete@helsinki.fi}
\affiliation{Department of Physics and Helsinki Institute of Physics, P.O.~Box 64, FI-00014 University of Helsinki, Finland}
\author{Mika Nurmela}
\email{mika.nurmela@helsinki.fi}
\affiliation{Department of Physics and Helsinki Institute of Physics, P.O.~Box 64, FI-00014 University of Helsinki, Finland}
\author{Risto Paatelainen}
\email{risto.paatelainen@helsinki.fi}
\affiliation{Department of Physics and Astronomy, FI-20014 University of Turku, Finland}
\affiliation{Department of Physics and Helsinki Institute of Physics, P.O.~Box 64, FI-00014 University of Helsinki, Finland}
\author{Kaapo Seppänen}
\email{kaapo.seppaenen@unibe.ch}
\affiliation{Institute for Theoretical Physics,
University of Bern,
Sidlerstrasse 5, 3012 Bern, Switzerland}
\author{Saga Säppi}
\email{sappi@ieec.cat}
\affiliation{Institute of Space Sciences (ICE, CSIC), Campus UAB,
Carrer de Can Magrans, 08193 Barcelona, Spain, and
Institut d’Estudis Espacials de Catalunya (IEEC), 08034 Barcelona, Spain}
\author{Aleksi Vuorinen}
\email{aleksi.vuorinen@helsinki.fi}
\affiliation{Department of Physics and Helsinki Institute of Physics, P.O.~Box 64, FI-00014 University of Helsinki, Finland}

\begin{abstract}

Extending the weak-coupling expansion of the pressure of cold and dense quark matter to Next-to-Next-to-Next-to-Leading order (N3LO) has remained an open problem since the classic N2LO result of Freedman and McLerran in 1977.
Here we present the complete N3LO pressure, including the previously unknown contribution from four-loop vacuum diagrams containing massless quark loops.
We assess the perturbative uncertainty through renormalization-scale variation and by estimating the effect of missing higher-order contributions and compare the result to lower-order predictions.
\end{abstract}

\maketitle

\section{Introduction}

As suggested by its very name, the strong nuclear interaction, mediated by gluons and described by Quantum Chromodynamics (QCD), is strongly coupled at low energies.
This makes QCD the computationally most challenging part of the Standard Model, a difficulty reflected in the fact that its phase diagram remains poorly understood away from small baryon densities, where lattice QCD provides a nonperturbative first-principles computational method \cite{Brambilla:2014jmp}.
In particular, the cold and dense corner of the phase diagram remains largely uncharted \cite{Fukushima:2010bq}, leaving fundamental questions about the nature of the deconfinement transition and the equation of state (EoS) of neutron-star (NS) matter unresolved.

With direct lattice calculations hindered by the sign problem \cite{deForcrand:2009zkb,Nagata:2021ugx}, the properties of dense QCD matter must be inferred through more indirect approaches.
One promising strategy combines first-principles results at low and high baryon densities, respectively obtainable from chiral effective field theory (CEFT) \cite{Drischler:2017wtt} and perturbative QCD (pQCD) \cite{Ghiglieri:2020dpq}, with astrophysical observations to infer the NS-matter EoS  \cite{Kurkela:2014vha,Annala:2017llu}.
This approach has already produced robust Bayesian bounds on the EoS and related quantities \cite{Raaijmakers:2021uju,Pang:2021jta,Legred:2021hdx,Komoltsev:2023zor,Annala:2023cwx,Gorda:2025aiu}, as well as indications of the likely presence of deconfined quark matter (QM) inside the cores of massive NSs \cite{Annala:2019puf,Fujimoto:2022ohj,Marczenko:2022jhl,Annala:2023cwx}.

As repeatedly demonstrated in the literature (see, e.g., Refs.~\cite{Komoltsev:2021jzg,Gorda:2022jvk}), the high-density constraint from pQCD has a substantial impact on the inferred NS-matter EoS at NS core densities, providing strong motivation to extend the weak-coupling expansion of the pressure of cold quark matter beyond the classic Next-to-Next-to-Leading Order (N2LO) result of Freedman and McLerran \cite{Freedman:1976ub}.
Systematic work carried out over the past decade has indeed produced a series of improvements on this result, covering all soft contributions at N3LO, related to chromoelectric screening at distances of order $1/(g\mu)$, with $g$ the QCD coupling and $\mu$ the quark chemical potential \cite{Gorda:2018gpy,Gorda:2021znl,Gorda:2021kme,Gorda:2023mkk}.
A 2023 study completed the determination of these contributions from the Hard-Thermal-Loop (HTL) effective theory \cite{Gorda:2023mkk}, leaving only the hard four-loop contribution undetermined, and noted that the value of this remaining term had a significant effect on the accuracy of the full N3LO result.

While conceptually straightforward, determining the missing hard contribution presents a formidable technical challenge: the evaluation of all four-loop one-particle-irreducible (1PI) vacuum diagrams of QCD containing at least one quark loop.
Although some progress had been achieved using tools such as cutting rules \cite{Ghisoiu:2016swa} and four-dimensional Integration-by-Parts (IBP) relations \cite{Osterman:2023tnt}, it was only the recent introduction of the dense Loop–Tree Duality approach that made the computation realistic \cite{Navarrete:2024zgz,Karkkainen:2025nkz,Seppanen:2025owq}.
In short, this method employs systematic integrand-level manipulations as well as  ultraviolet (UV) and infrared (IR) subtractions to recast the diagrams as finite multidimensional integrals, which are subsequently evaluated with Monte Carlo methods.

\begin{figure*}[t!]
    \centering
    \includegraphics[scale=0.62]{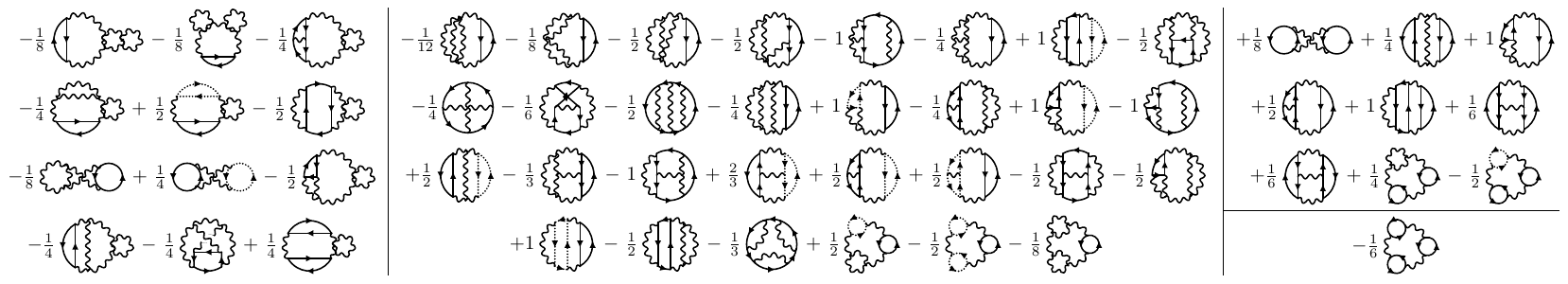}
    \caption{The 52 four-loop 1PI vacuum diagrams of QCD that contain at least one quark loop. The leftmost graphs vanish identically, while the others are grouped into three sectors according to the number of fermion loops they contain.}
    \label{fig:p4diags}
\end{figure*}

Here, we report the outcome of this computation, completing a programme initiated nearly a decade ago \cite{Gorda:2018gpy}.
Building on the IR cancellations established in Ref.~\cite{Karkkainen:2025nkz}, the main remaining task was to bring the more than 100 master integrals into a numerically tractable form and evaluate them.
This has required significant algorithmic developments, which are discussed in a longer companion paper alongside the extensive consistency checks we have performed \cite{companion}.
In the paper at hand, we instead concentrate on the analysis of the result, including a thorough estimation of its theoretical uncertainty.

\section{Background and computation}

We are interested in the weak-coupling expansion of the pressure of dense unpaired quark matter, evaluated up to and including its $O(\alpha_s^3)$ term in the limit of vanishing temperature and quark masses.
While results applicable to general numbers of colors and massless quark flavors are provided in the End Matter, here we restrict our attention to the physically most interesting case $N_c=N_f=3$, relevant for the thermodynamic properties of matter inside neutron-star cores \footnote{Note that in NS-matter EoS inference, the perturbative pressure is only used at quark chemical potentials much larger than the strange quark mass, while the charm quark is too massive to be present inside physical neutron-star cores.}.
We furthermore set all quark chemical potentials to agree, $\mu_f=\mu=\mu_\mathrm{B}/3$ with $\mu_\mathrm{B}$ the baryochemical potential, which ensures both local charge neutrality and beta equilibrium with a vanishing electron density.

Under these assumptions, the N3LO pressure takes the form \cite{Gorda:2023mkk}
\begin{widetext}
\begin{eqnarray}
\frac{p}{p_{\text{free}}} &=& 1 - 2\bigg(\frac{\as}{\pi}\bigg) - 3\bigg(\frac{\as}{\pi}\bigg)^2\left[\ln \left (3\frac{\as}{\pi} \right )
+ 3 \ln X + 5.002070\right]
 + 9\bigg(\frac{\as}{\pi}\bigg)^3\Biggl[\frac{11}{12}\ln^2\left (3\frac{\as}{\pi} \right ) \nonumber \\
 &-&\bigg(3\ln X + 6.5968(12)\bigg)\ln \left (3\frac{\as}{\pi} \right )
- \frac{9}{2}\ln^2 X -18.283988 \ln X  + 5.1342(48) + \frac{2}{3}c_0\Biggr]+O(\alpha_s^4), \label{eq:presformv1}
\end{eqnarray}
where  $p_{\text{free}} = 3\mu^4/(4\pi^2)$ denotes the pressure of a free Fermi gas of quarks
in beta equilibrium, $\as = \as(\Lbar)$ is the renormalized strong coupling constant in the \MSbar\, scheme at the renormalization scale $\Lbar$, and $X \equiv \Lbar/(2\mu)$.
\end{widetext}

The values of the coefficients explicitly shown in the above expansion are the result of systematic work carried out over several decades.
Building on earlier work by Baym and Chin \cite{Baym:1975va}, the N2LO result on the first line was completed close to 50 years ago \cite{Freedman:1976ub} and re-evaluated in the \MSbar~renormalization scheme in 2003 \cite{Vuorinen:2003fs}.
The N2LO term logarithmic in $\alpha_s$ arises from long-range (soft) gauge fields carrying four-momenta of order the electric screening mass $m_\text{E}\sim g\mu$, the contributions of which can be accounted for through the HTL effective theory \cite{Braaten:1989mz,Manuel:1995td}.

Similarly, the double and single logs in $\alpha_s$, visible in the $O(\alpha_s^3)$ contribution, arise either purely from soft fields or from their interactions with hard excitations with momenta of order $\mu$ (see also the related QED calculations \cite{Gorda:2022fci,Gorda:2022zyc}).
The double log was first evaluated in 2018 \cite{Gorda:2018gpy} and subsequently incorporated into an all-order leading-log resummation \cite{Fernandez:2021jfr}, while the remaining contributions involving soft fields were determined in 2021 \cite{Gorda:2021znl,Gorda:2021kme} and 2023 \cite{Gorda:2023zwy,Gorda:2023mkk}, revealing the value of the single-log coefficient.
Finally, we note that all logs of $X$ appearing in the N3LO result can be obtained from the N2LO pressure through renormalization-group arguments.

In the present work, we set out to determine the unknown N3LO constant $c_0$, which represents the contribution of the hard momentum scale and is given by the sum of all 52 four-loop 1PI vacuum diagrams of the theory containing at least one fermion loop. 
As indicated in Fig.~\ref{fig:p4diags}, altogether 12 of these graphs vanish identically due to the presence of a scalefree subdiagram or the exact vanishing of the color trace \footnote{Note that we employ dimensional regularization to regulate both UV and IR divergences.}, while the rest form three natural subgroups according to the number of fermion loops they contain.
These graphs were recently analyzed in Ref.~\cite{Karkkainen:2025nkz}, which demonstrated the vanishing of the covariant gauge parameter $\xi$ from the final result, the cancellation of all IR divergences against the soft and mixed contributions, and the reduction of the $O(10^5)$ integrals to altogether 114 masters upon the application of a so-called canonicalization procedure \cite{Navarrete:2024ruu}.

\begin{figure}[t]
    \centering
    \includegraphics[width=1.0\linewidth]{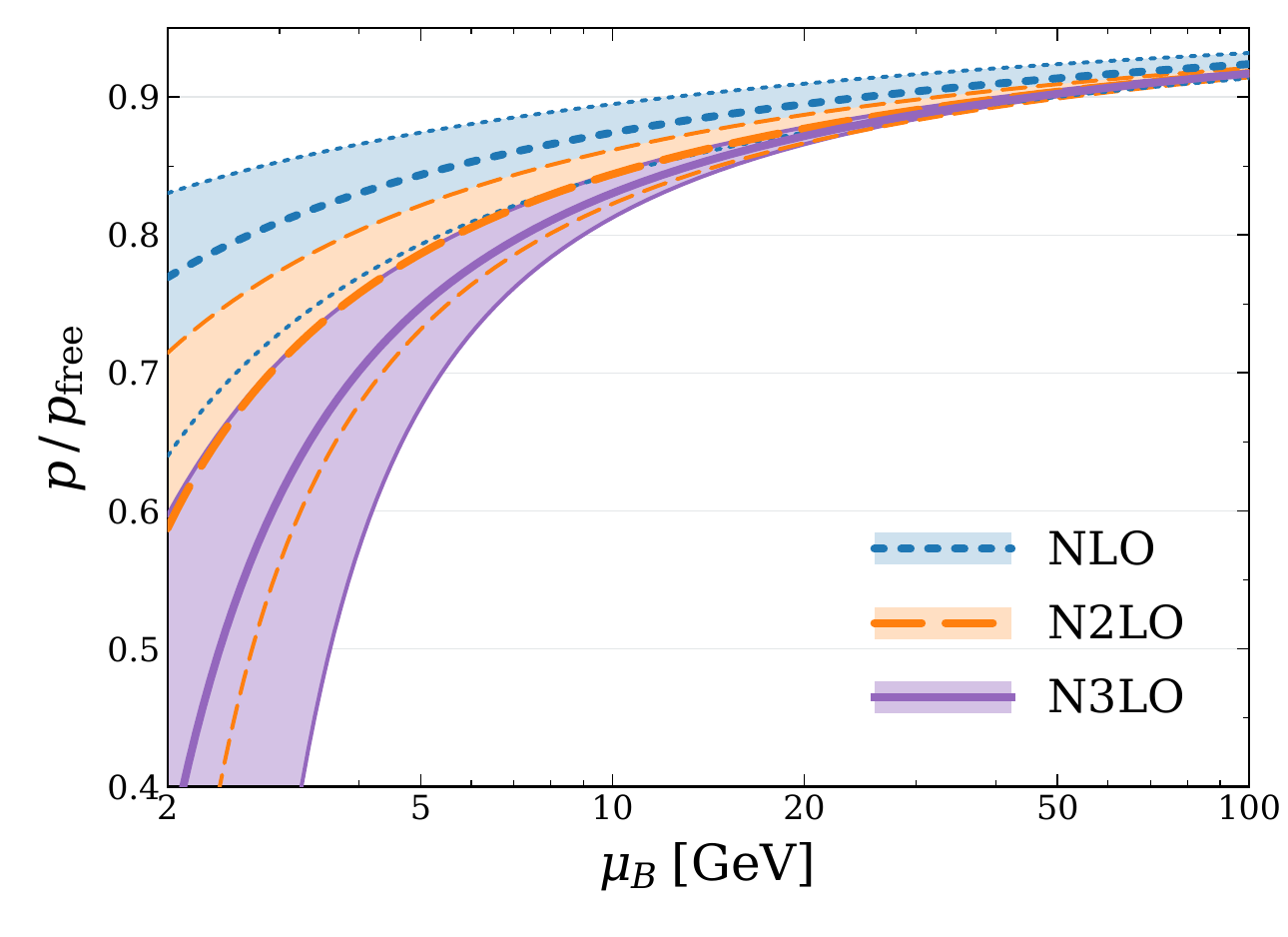}
    \caption{The perturbative pressure of cold and dense quark matter for $N_f=3$ massless quarks at a common chemical potential $\mu_f=\mu_\mathrm{B}/3$, normalized by the free pressure $p_{\mathrm{free}}$.
    The NLO, N2LO, and N3LO bands show the variation over $1/2\leq X\leq 2$, with higher-order bands drawn on top of lower-order ones and the corresponding $X=1$ results indicated by thick dotted, dashed, and solid curves, respectively. 
    The coupling $\alpha_s$ is evolved at one-, two-, and three-loop orders, respectively, with $\alpha_s(2\,\mathrm{GeV})=0.2994$ at each order.}
    \label{fig:pressure_log}
\end{figure}

Since the publication of Ref.~\cite{Karkkainen:2025nkz}, we have improved the implementation of the canonicalization algorithm through the inclusion of four-dimensional IBP relations, leading to a reduced set of only 78 master integrals.
The pressure was further divided into six subgroups based on the scaling of the terms with $N_c$ and $N_f$, visible in Eq.~(\ref{eq:c0_general}) of the End Matter, while the practical evaluation of the masters involves a mixture of techniques, explained in more detail in the companion paper \cite{companion}.
Broadly speaking, simpler topologies are typically approached with analytic or semi-analytic methods while more complicated cases are attacked using dense LTD.
In the latter computation, we have heavily relied on the Symbolica computer algebra system \cite{Ruijl_Symbolica} and have used altogether roughly a million CPU hours of supercomputing time provided by the Finnish Centre for Scientific Computing CSC.

\section{The N3LO result}

\begin{figure}
    \centering
    \includegraphics[width=0.9\linewidth]{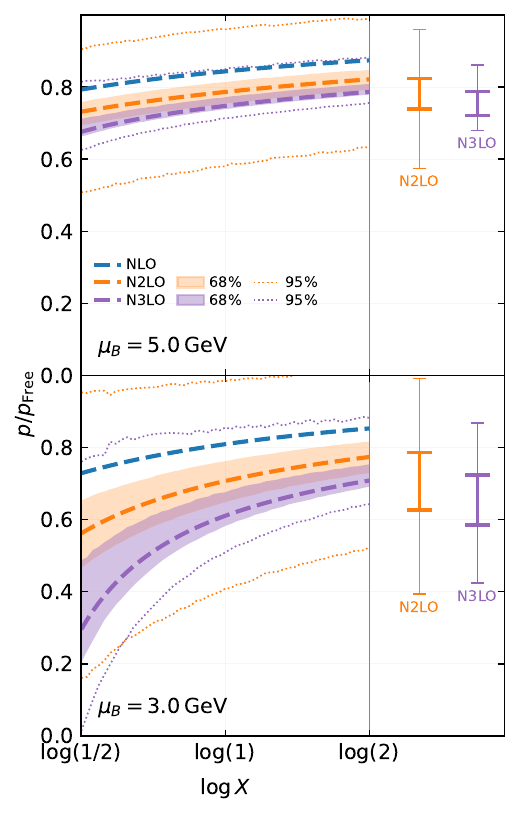}
    \caption{Uncertainty estimation at $\mu_\mathrm{B}=5\;\mathrm{GeV}$ (top) and $\mu_\mathrm{B}=3\;\mathrm{GeV}$ (bottom). 
    The left panels show the $X$-dependence of the pressure, normalized by $p_{\mathrm{free}}$, while the blue, orange, and purple dashed lines represent the NLO, N2LO, and N3LO results, respectively. 
    The shaded bands (dotted lines) finally indicate the $68\%$ ($95\%$) posterior credible intervals obtained with the \emph{abc} model of Ref.~\cite{Duhr:2021mfd}, conditioned separately at each value of $X$. 
    On the right, the error bars display the corresponding credible intervals at N2LO and N3LO after marginalizing over $1/2\leq X\leq2$, accounting jointly for missing-higher-order and renormalization-scale uncertainties.}
    \label{fig:renormalization-scale-dep}
\end{figure}

The main deliverable of this paper is a numerical value for the non-logarithmic $O(\alpha_s^3)$ coefficient of Eq.~(\ref{eq:presformv1}),
\begin{equation}
c_0=-40.84(5),
\end{equation}
which corresponds to a numerical uncertainty of approximately $0.1\%$.
With this result, reproduced for general $N_c$ and $N_f$ in the End Matter, the four-loop pressure of cold and dense quark matter is complete.
Given the independent verification of the result presented in Ref.~\cite{abreu}, little doubt remains about the correctness of the result.

\begin{figure*}[t]
    \centering
    \includegraphics[width=0.9\linewidth]{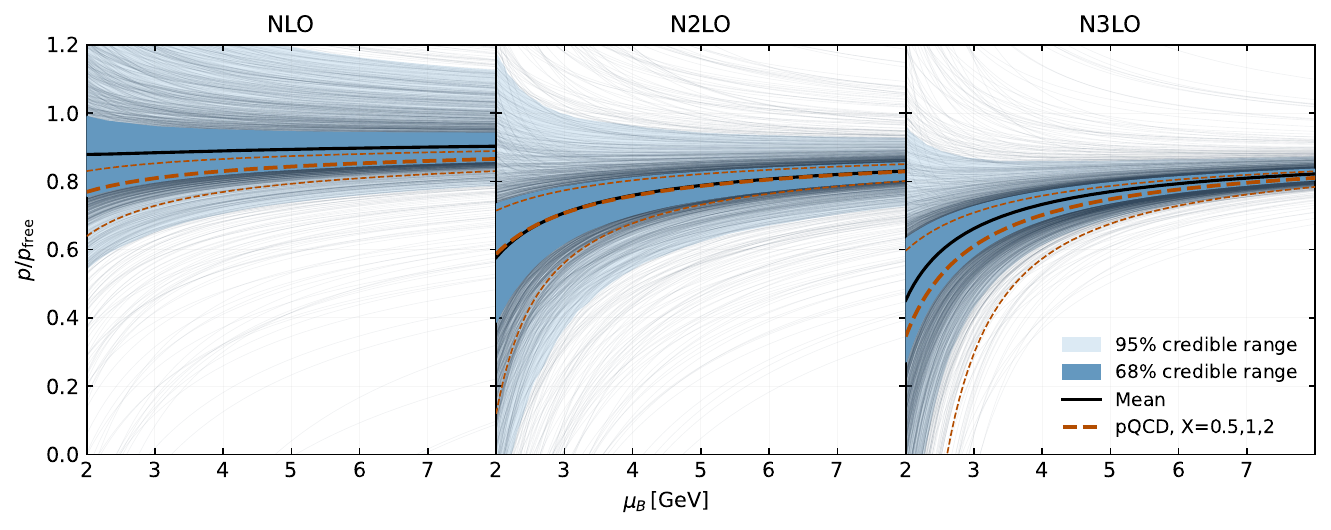}
    \caption{Combined renormalization-scale and missing-higher-order uncertainty estimates for the normalized pressure at NLO (left), N2LO (center), and N3LO (right), obtained with the scale-marginalized \emph{abc} model of Ref.~\cite{Duhr:2021mfd}. The dark (light) blue bands correspond to the $68\%$ ($95\%$) posterior credible intervals, and the black curves show the posterior means. The orange dashed curves indicate the strict perturbative results at $X=1/2,1,2$. The thin lines outside the $68\%$ credible intervals show individual sampled EoSs in the tails of the posterior distribution.}
    \label{fig:abc2}
\end{figure*}

In Fig.~\ref{fig:pressure_log}, we inspect the behavior of the result as a function of $\mu_\mathrm{B}$ and the renormalization scale $\Lbar$, which we vary from $X=1/2$ to 2, following the traditional conventions of the field; as discussed below in more detail, this should, however, not be taken as an estimate for the true theoretical uncertainty of the result.
Immediate observations include an apparent shift of the pressure towards lower values while maintaining a substantial renormalization-scale dependence at small densities, which both appear to be driven by the sector linear in $N_f$.
It is interesting to compare this behavior to that seen in the recently completed N3LO pressure of hot Yang-Mills theory \cite{Kajantie:2026hgd}, where the shifts between subsequent orders are much larger but the N3LO result is nevertheless in excellent agreement with lattice data. 
We also note that the perturbative corrections in QCD are significantly larger than those in QED even at the same numerical value of the respective coupling constants \cite{Karkkainen:2026yak}.

\section{Uncertainty quantification}

To obtain a quantitative estimate of the theoretical uncertainty of the perturbative pressure, two sources must be accounted for: the result's residual dependence on the renormalization-scale parameter $X$ and the uncertainty arising from missing higher-order terms in the perturbative expansion.
The scale dependence of the N2LO and N3LO results, visible already in Fig.~\ref{fig:pressure_log}, is inspected in Fig.~\ref{fig:renormalization-scale-dep} at two different values of $\mu_\mathrm{B}$.
At $\mu_\mathrm{B}=5.0$ GeV, it is weak but still somewhat larger than the differences between successive perturbative orders at fixed $X$, but as $\mu_\mathrm{B}$ decreases, it becomes increasingly pronounced at small $X$.
Outside this problematic regime at low chemical potentials, the perturbative contributions nevertheless decrease in magnitude with increasing loop order.

Following earlier work on both QCD and QED \cite{Gorda:2023usm,Karkkainen:2026yak}, we estimate the missing-higher-order uncertainty at each $\mu_\mathrm{B}$ and $X$ using the asymmetric \emph{abc} model of Ref.~\cite{Duhr:2021mfd} (see also \cite{Semposki:2025etb}).
This model treats the perturbative coefficients as draws from a statistical distribution common to all perturbative orders, infers its parameters from known coefficients, and estimates the missing-higher-order error from the posterior distribution of the first omitted term.
The resulting $68\%$ and $95\%$ credible intervals describing the estimated truncation uncertainty are shown in Fig.~\ref{fig:renormalization-scale-dep}, with the N3LO predictions lying within the N2LO $95\%$ intervals over the displayed scale range.

To combine the fixed-scale distributions, we treat $X$ as a nuisance parameter and integrate $X$ from 1/2 to 2 using the scale-marginalization prescription introduced in Ref.~\cite{Bonvini:2020xeo} and further discussed in Ref.~\cite{Duhr:2021mfd} (see also \cite{Gorda:2023usm,Karkkainen:2026yak}).
The resulting credible intervals are displayed as the isolated bars in Fig.~\ref{fig:renormalization-scale-dep}, demonstrating that the compatibility between the two orders persists after scale marginalization. 
This provides a consistency check on the uncertainty estimates at both chemical potentials.

In Fig.~\ref{fig:abc2}, we finally see the full $\mu_\mathrm{B}$ dependence of our final result at three successive perturbative orders.
To obtain a posterior distribution for the entire EoS, rather than for the pressure independently at each value of $\mu_\mathrm{B}$, we estimate the first omitted term using the \emph{abc} model at a reference chemical potential of $\mu_\mathrm{B}=3.0$ GeV.
Each sampled contribution is then extrapolated to other values of $\mu_\mathrm{B}$ using the running of $\alpha_s$, keeping the sampled coefficient fixed.
This procedure yields an ensemble of EoSs with correlated uncertainties across chemical potentials, allowing for a consistent estimation of uncertainties also in derivatives of the pressure.

While the reduction in the total uncertainty is more pronounced at higher chemical potentials, the inclusion of the N3LO contribution also reduces the uncertainty at moderate density.
At larger values of $X$, different choices of the renormalization scale yield similar values of the pressure, so their contributions to the marginalized distribution accumulate around these pressure values, enhancing the probability density in this region.
In addition, the scale-marginalization prescription weights different values of $X$ according to the Bayesian evidence of the \emph{abc} model, favoring regions where the observed perturbative series is more compatible with the assumptions of the model.
In the present case, this favors larger values of $X$, where the perturbative series exhibits better convergence, and explains why the mean of the Bayesian estimate lies somewhat above the pQCD partial sum evaluated at $X=1$.

\section{Discussion}

In this Letter, we have completed the determination of the N3LO pressure of cold and dense unpaired quark matter for an unspecified number of colors and massless quark flavors.
For the physical case of $N_c=N_f=3$, this provides crucial input for the quest to better understand the thermodynamics of dense QCD matter, essential for turning the influx of observational data on neutron stars into robust lessons about strong-interaction physics.
Owing to the Sign Problem of lattice QCD at nonzero density, perturbative QCD plays an important role in this effort by providing a first-principles high-density constraint that, when combined with nuclear theory and astrophysical observations, restricts the possible behavior of matter inside neutron-star cores \cite{Kurkela:2014vha,Annala:2017llu,Komoltsev:2021jzg,Gorda:2022jvk}.

Our result completes the first new perturbative order since the classic N2LO calculation by Freedman and McLerran, submitted to Physical Review D nearly 50 years ago and published in August 1977 \cite{Freedman:1976xs,Freedman:1976ub}.
Reaching this point has required progress on two distinct fronts.
On one hand, the systematic treatment of long-wavelength gluonic fields within the HTL effective theory culminated in the determination of the soft and mixed N3LO contributions to the pressure in 2021 and 2023, respectively \cite{Gorda:2021znl,Gorda:2021kme,Gorda:2023mkk}.
At the same time, the remaining hard contribution required the evaluation of a large set of four-loop master integrals at nonzero chemical potentials, the complexity of which had long prevented completion of the expansion.
By determining this contribution, we have now successfully combined the physics of the two scales into a complete perturbative result at N3LO.

A decisive ingredient in overcoming the final computational obstacles was the emergence of thermal Loop–Tree Duality \cite{Navarrete:2024zgz,Karkkainen:2025nkz,Seppanen:2025owq,Capatti:inprep}, which, together with intricate local ultraviolet and infrared subtractions, has allowed us to reduce highly complex loop integrations to a tractable numerical problem.
Its applicability extends beyond the zero-temperature limit, as demonstrated by its recent uses in determining the two-loop effective potential of a class of Beyond-the-Standard-Model theories \cite{Navarrete:2025yxy} and completing the N3LO pressure of hot Yang–Mills theory \cite{Kajantie:2026hgd}.
These developments provide a systematic basis for extending thermodynamic calculations to still higher perturbative orders, which are currently becoming tractable for AI-aided approaches.

Finally, we note that the application of the N3LO pressure to neutron-star-matter EoS inference is work in progress, and it remains to be seen how the observed downward shift in the pressure affects such calculations.
A central consideration here is related to the uncertainty assigned to the high-density constraint, particularly at the lower chemical potentials where substantial renormalization-scale dependence remains.
The analysis presented here combines this scale sensitivity with estimates of missing higher-order contributions, providing a basis for propagating the perturbative uncertainty into the inferred EoS.
Incorporating this information into astrophysical analyses will allow us to assess the implications of the new result for the properties and phase structure of QCD matter inside neutron stars.

\emph{Acknowledgements.}---%
During the final cross-checks of our result, we learned that another collaboration, with one author in common, had obtained a value of $c_0$ consistent with ours in a fully independent calculation using different methods \cite{abreu}. We subsequently coordinated the simultaneous release of the papers together.

We thank Zeno Capatti, Valentin Hirschi, Lucien Huber, Niko Jokela, Keijo Kajantie, Guy Moore, Juuso Österman, Paul Romatschke, Kari Rummukainen, and York Schröder for useful discussions. The work has been supported by  the European Research Council through projects ExPertQCD, grant no.~101231521, and StellarQCD, grant no.~101268022; the Research Council of Finland through projects 354533 and 347499 as well as the Centre of Excellence in Neutron-Star Physics, project 374062; and the Research Council of Norway through the FRIPRO programme, project CoreQCD (grant no.~361873). Computational resources have been provided by CSC - IT Center for Science, Finland.

\emph{AI statement.}---%
ChatGPT 6.3 Astra (OpenAI) has been used to produce figures and improve the discussion, but no AI tools have been used to perform the calculations presented in this manuscript.

\makeatletter
\g@addto@macro\@FMN@list{\vspace{6pt}}
\makeatother
\bibliography{refPRL.bib}

\begin{widetext}

\newpage

\section{End matter}

\appendix

\begin{table}[h]
\centering
\renewcommand{\arraystretch}{1.65}
\begin{ruledtabular}
\begin{tabular}{clc}
Coefficient
& General $N_c$ and $N_f$
& $N_c=N_f=3$
\\
\hline
\noalign{\vskip 3pt}
$a_{1,1}$
& $-\dfrac{3d_A}{4N_c}$
& $-2$
\\[4pt]
$a_{2,1}$
& $-\dfrac{3d_A}{8N_c}$
& $-1$
\\[3pt]
$a_{2,2}$
& $b_0 a_{1,1}$
& $-3$
\\[3pt]
$a_{2,3}$
& $\displaystyle
d_A\bigg[
\frac{1}{N_c}
\left(
\frac{11}{6}
-\frac{\pi^2}{8}
-\frac{5}{4}\ln 2
+\ln^2 2
-\frac{3}{16}\delta
\right)
-\frac{415}{192N_f}
-\frac{51}{64N_c^2N_f}
\bigg]$
& $-5.002070$
\\[5pt]
$a_{3,1}$
& $\dfrac{11d_A}{32N_f}$
& $\dfrac{11}{12}$
\\[3pt]
$a_{3,2}$
& $\displaystyle
d_A\left[
\frac{0.023665}{N_c}
-\frac{2.4396(5)}{N_f}
-\frac{0.52037}{N_c^2N_f}
\right]$
& $-6.5968(12)$
\\[5pt]
$a_{3,3}$
& $2b_0a_{2,1}$
& $-3$
\\[3pt]
$a_{3,4}$
& $b_0^2a_{1,1}$
& $-\dfrac{9}{2}$
\\[3pt]
$a_{3,5}$
& $b_0a_{2,1}+2b_0a_{2,3}+b_1a_{1,1}$
& $-18.283988$
\\[3pt]
$a_{3,6}$
& $\displaystyle
d_A\left[
\frac{0.10091}{N_c}
+\frac{1.7864(18)}{N_f}
+\frac{0.34245}{N_c^2N_f}
+\frac{3c_0}{4N_cN_f}
\right]$
& $-22.09(4)$
\\[5pt]
\end{tabular}
\end{ruledtabular}
\caption{
Coefficients entering the weak-coupling expansion of the pressure in Eq.~\eqref{eq:pressure_general} for both general $N_c$ and $N_f$ and the physical limit $N_c=N_f=3$.
In our normalization, the beta-function coefficients read $b_0=11N_c/(6N_f)-1/3$ and $b_1=17N_c^2/(12N_f^2)+1/(8N_cN_f) -13N_c/(24N_f)$, while the constant $\delta\simeq-0.85638$, defined in \cite{Vuorinen:2003fs}, is independent of $N_c$ and $N_f$.
The numbers in parentheses indicate the numerical uncertainties of the last quoted digits.
}
\label{tab:pressure_coefficients}
\end{table}

\section{Complete N3LO pressure for general \texorpdfstring{$N_c$}{Nc} and \texorpdfstring{$N_f$}{Nf}}

For completeness, we present here a result for the N3LO pressure for unspecified values of  $N_c$ and $N_f$, i.e.~working with $\mathrm{SU}(N_c)$ gauge theory coupled to $N_f$ massless fundamental-representation quarks at equal quark chemical potentials $\mu$.
Following the notation of Ref.~\cite{Gorda:2023mkk}, we write
\begin{equation}
\begin{aligned}
\frac{p}{p_{\rm free}}
={}& 1 + \left(\frac{\alpha_s}{\pi}\right)a_{1,1}
+ N_f\left(\frac{\alpha_s}{\pi}\right)^2
\left[
a_{2,1}\ln\left(N_f\frac{\alpha_s}{\pi}\right)
+ a_{2,2}\ln X
+ a_{2,3}
\right]
\\
&+ N_f^2\left(\frac{\alpha_s}{\pi}\right)^3
\bigg[
a_{3,1}\ln^2\left(N_f\frac{\alpha_s}{\pi}\right)
+ a_{3,2}\ln\left(N_f\frac{\alpha_s}{\pi}\right)
+ a_{3,3}\ln\left(N_f\frac{\alpha_s}{\pi}\right)\ln X
\\
&\hspace{42mm}
+ a_{3,4}\ln^2 X
+ a_{3,5}\ln X
+ a_{3,6}
\bigg]
+ O(\alpha_s^4),
\end{aligned}
\label{eq:pressure_general}
\end{equation}
where $p_{\rm free}=N_c N_f\mu^4/(12\pi^2)$ is the pressure of a free gas of $N_f$ massless quarks, $\alpha_s\equiv\alpha_s(\bar\Lambda)$ is the strong coupling constant in the $\overline{\rm MS}$ scheme, and $X\equiv\bar\Lambda/(2\mu)$ as before.
All coefficients $a_{i,j}$ are collected in Table~\ref{tab:pressure_coefficients} together with their numerical values for $N_c=N_f=3$, with $d_A\equiv N_c^2-1$ denoting the dimension of the adjoint representation of the SU($N_c$) gauge group.

In this notation, the previously unknown constant $c_0$ entering $a_{3,6}$ now obtains the form
\begin{equation}
\begin{aligned}
c_0 ={}&
0.011(4)\,N_f
-5.58(4)\,\frac{C_F^2}{N_f}
+15.25(5)\,\frac{C_A C_F}{N_f}
-18.272(15)\,\frac{C_A^2}{N_f}
-3.17(5)\,C_F
+0.384(27)\,C_A ,
\end{aligned}
\label{eq:c0_general}
\end{equation}
where we have defined the group-theory invariants $C_A=N_c$ and $C_F=(N_c^2-1)/(2N_c)$.

\begin{figure}[t]
    \centering
    \includegraphics[width=1.0\linewidth]{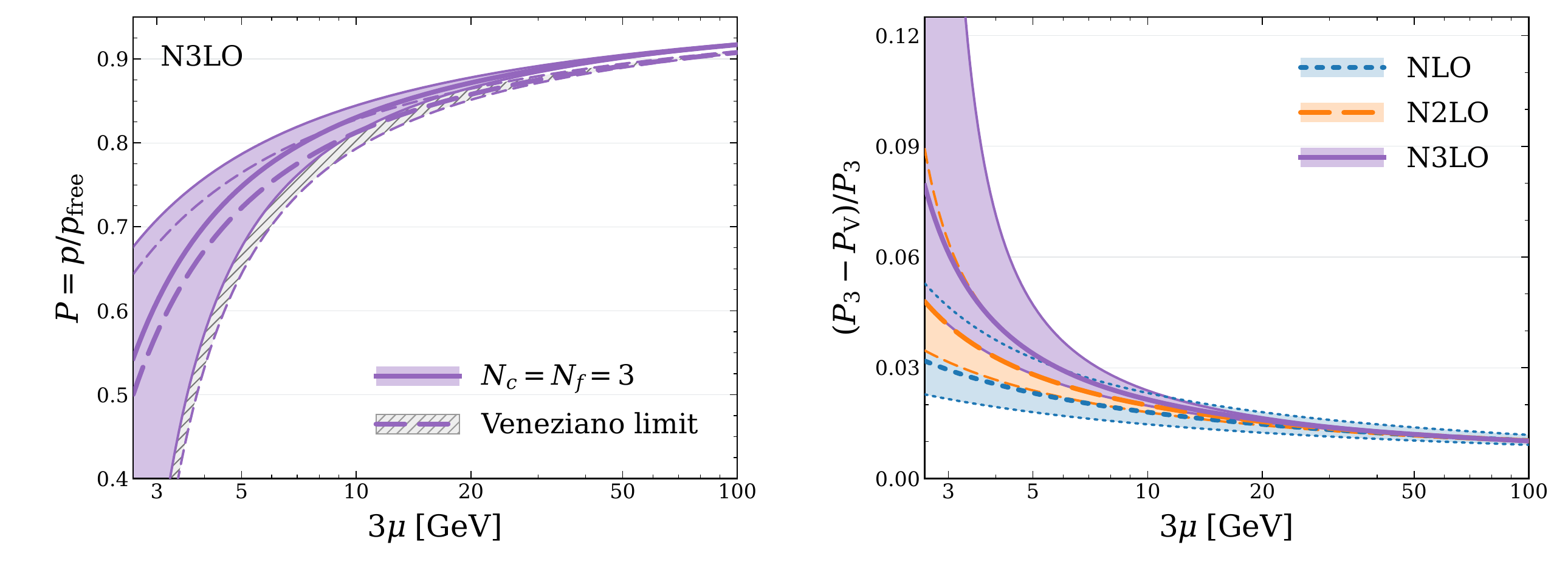}
\caption{Comparison of the normalized pressures $P=p/p_{\mathrm{free}}$ for $N_c=N_f=3$ and in the Veneziano limit at $N_f/N_c=1$ ($P_3$ and $P_{\mathrm V}$, respectively), with the left panel displaying the N3LO pressures and the right one the relative difference $(P_3-P_{\mathrm V})/P_3$ at NLO, N2LO, and N3LO.
The thick curves indicate the $X=1$ results, while bands show variation over $1/2\leq X\leq2$.}
    \label{fig:veneziano}
\end{figure}

\section{Veneziano limit}

Given that our result is known as a function of $N_c$ and $N_f$, we may trivially examine its behavior in the Veneziano limit, which is commonly employed in holographic calculations, such as the V-QCD model of Järvinen and Kiritsis \cite{Jarvinen:2011qe}.
In this limit, both $N_c$ and $N_f$ are simultaneously taken to infinity, keeping both $N_f/N_c$  and the 't Hooft coupling $\lambda=g^2N_c$ fixed.

In Fig.~\ref{fig:veneziano}, we compare the $N_f/N_c=1$ Veneziano limit to our result at $N_c=N_f=3$, normalizing both pressures by their free values $p_{\mathrm{free}}=N_cN_f\mu^4/(12\pi^2)$ and having all quark chemical potentials agree, so that the horizontal coordinate $3\mu$ corresponds to $\mu_\mathrm{B}$ in physical three-color QCD.
We moreover match $\lambda$ at $\Lbar=2\,\mathrm{GeV}$ using $\alpha_s^{(N_c=3)}(2\,\mathrm{GeV})=0.2994$ and evolve it with the beta function of each theory using one-, two-, and three-loop running couplings for the NLO, N2LO, and N3LO results, respectively.
The left panel compares the normalized N3LO pressures, while the right panel displays their relative difference, $(P_3-P_{\mathrm V})/P_3$, where $P\equiv p/p_{\mathrm{free}}$.

The normalized pressures display remarkably close agreement, with the Veneziano result lying slightly below the physical one.
As visible from the right panel, the relative N3LO difference at $X=1$ is approximately $0.034$ at $3\mu=5\,\mathrm{GeV}$ and $0.021$ at $3\mu=10\,\mathrm{GeV}$, increasing to $0.079$ for $3\mu=2.6\,\mathrm{GeV}$.
The comparison at successive orders shows that the agreement between the full pressures is already present at NLO and persists through N3LO, which partly reflects the common free-gas limit: finite-$N_c$ corrections are relatively larger when measured against the interaction contribution alone.
Nevertheless, the results indicate that the leading Veneziano limit captures the behavior of the normalized physical pressure well, providing a quantitative weak-coupling benchmark for descriptions of dense matter via models such as V-QCD.

\end{widetext}

\end{document}